%% file: main.tex
\documentclass[conference]{IEEEtran}
\IEEEoverridecommandlockouts
\usepackage[T1]{fontenc}
\usepackage{cite}
\usepackage{amsmath}
\usepackage{graphicx}
\usepackage{booktabs}
\usepackage{tabularx}
\usepackage{array}
\usepackage{float}
\usepackage[table]{xcolor}
\usepackage{microtype}
\usepackage{tikz}
\usepackage{fontawesome5}
\usetikzlibrary{arrows.meta,decorations.markings,calc}
\usepackage[hidelinks]{hyperref}

\newcommand{\pat}[1]{\textsc{#1}}

\newfloat{patternbox}{tb}{lob}
\floatname{patternbox}{Box}

\begin{document}

\title{Agentic Process Patterns: Teaching Students to Solve Timeless Challenges}

\author{\IEEEauthorblockN{Jonathan Bell}
\IEEEauthorblockA{Northeastern University\\Boston, MA, USA\\j.bell@northeastern.edu}
\and
\IEEEauthorblockN{Austin Henley}
\IEEEauthorblockA{Microsoft\\Redmond, WA, USA\\Austin.Henley@Microsoft.com}
\and
\IEEEauthorblockN{Michael Hilton}
\IEEEauthorblockA{Carnegie Mellon University\\Pittsburgh, PA, USA\\mhilton@cmu.edu}}

\maketitle

\begin{abstract}
Coding agents make it easy to build software that its developers cannot judge. In Norman's terms, agents narrow the gulf of execution and widen the gulf of evaluation. We argue that a pattern language is an effective way to teach students to cross both gulfs, because it gives them the breadth to choose an approach and the evidence to judge the result. Alexander devised the pattern language for architecture as a linked set of named patterns, each pairing a recurring problem with the core of its solution. His patterns mostly describe something built, as do the design patterns that software took from them. Ours describe what a person does when building software with an agent, and we call them agentic process patterns. Each pattern's solution produces evidence that a student can judge. Each pattern also rests on a timeless idea, such as essential complexity or Goodhart's law, because agents change the tools but not the challenges of building software for people. Design patterns have a weak record in teaching design, because students copy a pattern's structure without its problem. Agents make that copying effortless, but they also shrink the loop of applying a pattern and seeing its effect from weeks or months to hours or days, so a course can now teach the problem before the pattern. We contribute 12 candidate agentic process patterns, a sketch of how a course would teach them to majors and non-majors, and a plan to evaluate them.
\end{abstract}

\begin{IEEEkeywords}
software engineering education, coding agents, pattern languages
\end{IEEEkeywords}

\input{sections/intro}
\input{sections/patterns}
\input{sections/why}
\input{sections/catalog}
\input{sections/evaluation}
\input{sections/conclusion}

\bibliographystyle{IEEEtran}
\bibliography{refs}

\end{document}

%% file: sections/intro.tex
\section{Introduction}\label{sec:intro}

In 1987, Beck and Cunningham argued that ``computer users should write their own programs,'' and proposed pattern languages to carry the design knowledge that would make those programs good~\cite{beck1987using}. Coding agents have fulfilled that vision, and made programs easy to write. Anyone can now have one written, but the software design knowledge is no easier to acquire, either for CS majors or for the domain experts now building their own tools. Educators are asking when and how to teach agentic development. Many of the answers so far focus on setting the conditions for using AI, with course policies, AI tutors, and new assessments~\cite{lau2023ban,prather2023robots}. We propose an answer focused on content: what students should learn so that they can direct an agent and judge what it builds.

\input{sections/fig-cycle}

Donald Norman described two gaps between a person and a system~\cite{norman2013design} (Fig.~\ref{fig:cycle}). The \emph{gulf of execution} separates what you want from the actions that will make the system do it. For a programmer it is the distance from intent to working code. The \emph{gulf of evaluation} separates what the system did from your ability to tell whether it did what you wanted. For a programmer, that means judging whether the program does what you meant, including on inputs that you haven't yet tried and after the next change. Programming courses have mostly taught students to cross the gulf of execution. Agents seem to close it, since you describe what you want and code appears. What you leave unsaid, the agent fills in, and the difference between what you said and what you meant accumulates as what Storey calls intent debt~\cite{storey2026technical}. You find that debt only when you cross back over the gulf of evaluation, which agents have made wider because their choices are invisible to anyone without the experience to notice them. 

To teach students how to bridge the gulfs, we look to pattern languages. In Alexander's words, ``Each pattern describes a problem which occurs over and over again in our environment, and then describes the core of the solution to that problem, in such a way that you can use this solution a million times over, without ever doing it the same way twice''~\cite{alexander1977pattern}. Alexander wrote a pattern language for towns and buildings, and in \emph{The Timeless Way of Building} he described the practice behind it as ``thousands of years old, and the same today as it has always been''~\cite{alexander1979timeless}. For Alexander, what stays the same is how people build for people, whatever the tools and materials. The same holds for software. In his 2018 ICSE keynote, Brooks explained why \emph{The Mythical Man-Month}, published in 1975, still sold 10,000 copies a year: ``The book is not really about technology. It's really about people. The stage keeps changing, but the script doesn't change much''~\cite{brooks2018keynote}. Agents change the stage again, and the timeless challenges of building software for people are the script.

Software's design patterns describe the structure of code. Our \emph{agentic process patterns} describe the process that a person follows when building software with an agent, and each one rests on a timeless idea that Table~\ref{tab:patterns} names. We argue that a pattern language is an effective way to teach students to cross both gulfs, because its catalog gives the breadth to choose an approach and its solutions produce the evidence to judge the result.

We believe we should still teach programming, because writing code builds the expectations that evaluation depends on and develops the skills to decide what could be built next. But, as Shaw and Hilton put it, the skill is ``no longer simply writing programs''~\cite{shaw2025panic}. \S\ref{sec:patterns} defines agentic process patterns. \S\ref{sec:why} argues that good use of agents has to be taught directly, and that agents make patterns teachable in a course in a way design patterns were not. We contribute 12 candidate agentic process patterns in Alexander's form, with a sketch of how a course would teach them to majors and non-majors (\S\ref{sec:catalog}), and an evaluation plan that starts with whether people learn more from a pattern than from a prompt (\S\ref{sec:eval}).

%% file: sections/fig-cycle.tex
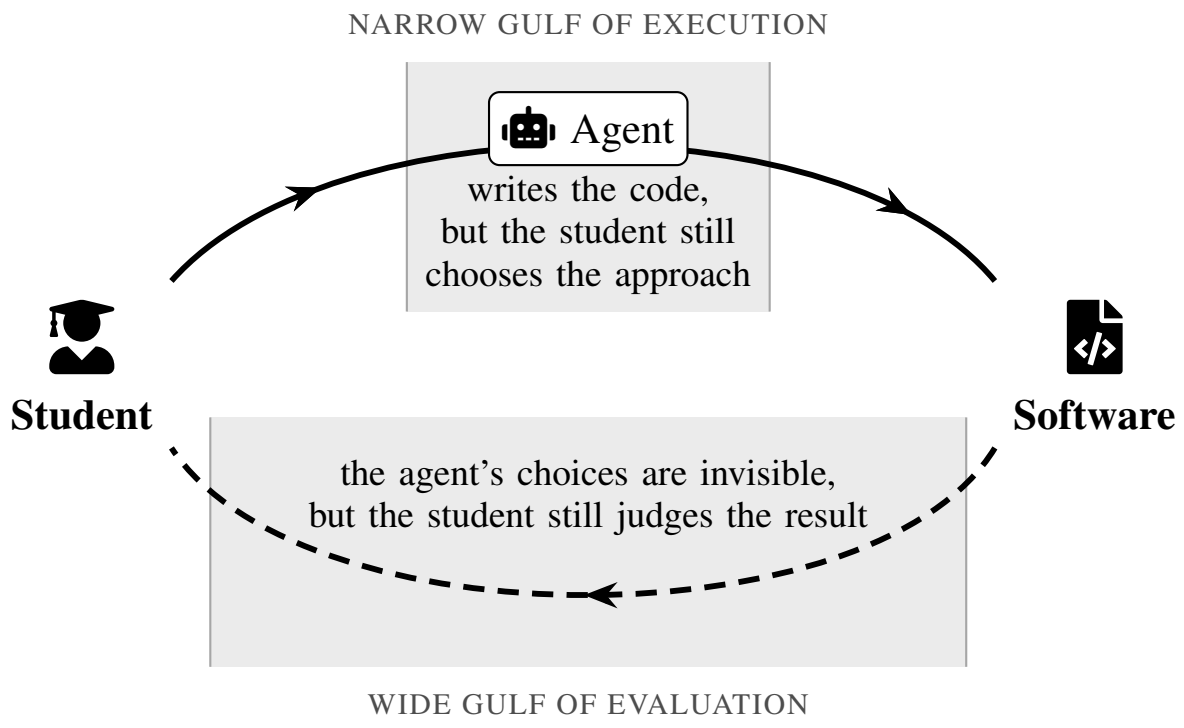
\begin{figure}[t]
\centering
\begin{tikzpicture}[font=\footnotesize, >={Stealth[length=2.2mm,width=1.7mm]},
  mid/.style={postaction={decorate}, decoration={markings, mark=at position #1 with {\arrow{>}}}}]
\fill[black!8] (-1.2,0.35) rectangle (1.2,2.0);
\draw[black!35] (-1.2,0.35) -- (-1.2,2.0) (1.2,0.35) -- (1.2,2.0);
\fill[black!8] (-2.5,-2.0) rectangle (2.5,-0.35);
\draw[black!35] (-2.5,-2.0) -- (-2.5,-0.35) (2.5,-2.0) -- (2.5,-0.35);
\node[font=\scriptsize\scshape, text=black!70] at (0,2.25) {narrow gulf of execution};
\node[font=\scriptsize\scshape, text=black!70] at (0,-2.25) {wide gulf of evaluation};
\node[align=center] (student) at (-3.35,0) {{\Large\faUserGraduate}\\[3pt]\textbf{Student}};
\node[align=center] (soft) at (3.35,0) {{\Large\faFileCode}\\[3pt]\textbf{Software}};
\draw[line width=1.1pt, mid=0.2, mid=0.88] (student.north east) .. controls (-1.7,1.75) and (1.7,1.75) .. (soft.north west);
\node[draw, rounded corners=2pt, fill=white, inner sep=2.5pt] at (0,1.56) {\faRobot\ Agent};
\node[font=\scriptsize, align=center] at (0,0.86) {writes the code,\\but the student still\\chooses the approach};
\draw[line width=1.1pt, dash pattern=on 4pt off 2.5pt, mid=0.5] (soft.south west) .. controls (1.9,-1.85) and (-1.9,-1.85) .. (student.south east);
\node[font=\scriptsize, align=center] at (0,-0.88) {the agent's choices are invisible,\\but the student still judges the result};
\end{tikzpicture}
\caption{Norman's two gulfs when an agent writes the code, drawn at different widths. The agent narrows the gulf of execution, although the student still has to choose the approach, and its invisible choices widen the gulf of evaluation. Crossing both gulfs takes the breadth to choose an approach and the evidence to judge the result.}\label{fig:cycle}
\end{figure}

%% file: sections/patterns.tex
\section{Agentic Process Patterns}\label{sec:patterns}

Alexander and his colleagues wrote their pattern language so that the people who would live in towns and buildings could design them~\cite{alexander1977pattern}. The software patterns community took up the idea of patterns for program design~\cite{gamma1994design}, for teaching~\cite{fincher2002pedagogical}, and for learning~\cite{iba2016pattern}. Most of the patterns in \emph{A Pattern Language} describe a thing to build, such as a \pat{Window Place}, a seat by a window. In \emph{The Timeless Way of Building}, though, a pattern ``is both a process and a thing''~\cite[p.~247]{alexander1979timeless}. Software's design patterns kept \emph{the thing} and mostly set the process aside. When an agent builds a thing, the student's part is the process of choosing an approach and judging the result. We see patterns for that process as a return to Alexander's original intent.

Agentic process patterns are not patterns for designing agents or agent workflows, which is what ``agentic design patterns'' usually means. A design pattern describes an artifact, and an agentic process pattern describes what a person does to get one and to judge it. Process patterns are not new. Coplien and Ambler wrote them for how an organization or a project develops software~\cite{coplien1995generative,ambler1998process}, while ours describe one person's work with an agent, much as Iba's pattern languages for learning describe human actions~\cite{iba2016pattern}. For working with agents, the first catalogs come from practitioners, such as Willison's ``chapter-shaped patterns''~\cite{willison2026agentic} and Kesseler's Augmented Coding Patterns~\cite{kesseler2026augmented}. Ours are meant to be taught and tested.

Each agentic process pattern has a name, a context (the problem), an example, and a sketch of the solution, as in Alexander. Evaluation works differently, though. Alexander could leave the judging to the people who use a place, because a \pat{Window Place} shows whether it works to anyone who sits in it. A 40,000-line pull request from an agent doesn't lend itself to evaluation in the same way. Nobody can see what it does on inputs that they haven't tried, and it's too big to review line by line. The agent has also filled in gaps in the specification with decisions that nobody made. Each solution therefore produces evidence that a student can judge, and the student still does the judging, as in Alexander. The patterns fall into two groups, one for each gulf in Fig.~\ref{fig:cycle}. On the short path from the student to the software (gulf of execution), the evidence is an approval, and on the long path back (gulf of evaluation), it comes from the software or from the student. An approval comes before the agent builds anything, when the student signs off on a plan, a rubric, or a script. Automated evidence, such as a held-out pass rate that CI reports on every change, comes from the software. A written prediction or a code walk gives evidence of understanding back to the student.

%% file: sections/why.tex
\section{The Case for Teaching These Patterns}\label{sec:why}

With an agent, both gulfs in Fig.~\ref{fig:cycle} call for judgment. Across the gulf of execution, the work moves up a level, from writing code to choosing the approach. The agent turns your prompts into code, so the hard part is knowing the options and what alternatives each step forward rules out. Software engineering used to be an inch wide and a mile deep: a few skills, above all writing code, practiced in great depth. It is now more like law or medicine, where expertise means recognizing which cases apply~\cite{schmidt1990cognitive} and what each one calls for. On the path back, across the gulf of evaluation, an agent's choices give off little information scent~\cite{pirolli1999foraging}.

People also misjudge the result. Participants with an AI assistant wrote less secure code and were more likely to believe it was secure~\cite{perry2023insecure}. In a randomized trial, experienced open-source developers forecast that AI would make them 24\% faster, were 19\% slower, and afterward still believed they had been 20\% faster~\cite{becker2025measuring}. Novices also misjudge it. In a lab study, some novices who were not struggling used generative AI to write code that they already meant to write. For those who were struggling, it compounded their difficulties, and they often thought they had done better than they had~\cite{prather2024widening}. Russinovich and Hanselman argue that agentic tools give senior engineers a boost while imposing an ``AI drag'' on early-career developers, who must steer, verify, and integrate the AI's output~\cite{russinovich2026redefining}.

The judgment therefore has to be taught, and taught directly. The digital native, skilled with technology because they grew up with it, is a myth~\cite{kirschner2017myths}, and for novices, minimal guidance is less effective and less efficient than instruction that guides them~\cite{kirschner2006minimal}. Lists of skills do not teach that judgment. Kam et al.\ studied 21 developers who use AI at work, sorted the skills that they need into four domains, such as core software engineering, and concluded that tomorrow's developers will need the skills of today's senior developers~\cite{kam2025what}. The list says what to know, but not how to decide which practice a situation calls for. That decision takes judgment, or taste. We define good use by its outcomes: a student better able to judge an agent's work, and software that does what was meant and stays open to the next change. Alexander's measure of a building was what he called the ``quality without a name''~\cite{alexander1979timeless}, and Gabriel read it in software as code that the people who maintain it can understand and imagine changing~\cite{gabriel1996patterns}. Our measures are narrower. R1 and R2 measure learning, and R4 rates code quality blind (\S\ref{sec:eval}).

Patterns can carry judgment, because recognizing which case applies is what a pattern language is for. A pattern names a situation and what to do in it. A catalog of them can pass on some of a senior developer's judgment while students are still in school. Glassman et al.\ argue that people need help to notice an AI's choices and to get the context to judge them~\cite{glassman2024resilient}, and \pat{Show Your Choices} gives that help.

Most of these patterns are software engineering principles that we always wanted to teach. Design patterns, the obvious precedent for teaching with patterns, have a weak record in teaching design. The controlled evidence mostly concerns maintaining code that already uses them, as when naming a program's design patterns in its comments made related maintenance tasks faster or less error-prone~\cite{prechelt2002two}. A review found ``some qualitative indication that they do not help novices learn about design''~\cite{zhang2012effectiveness}, and studies of teaching them found the same failure more than once. Students copied a pattern's structure before they understood it~\cite{gestwicki2008teaching}, and they struggled to say which problem a pattern solves~\cite{chatzigeorgiou2008empirical}. We think part of the reason is time. The loop of applying a pattern and seeing its effect took longer than a course. To find out whether a design was open to the next change, a student had to write that change by hand. With an agent, the loop takes an hour or a day. A student can run \pat{Next-Change Probe} in a lab, having the agent make the likely next change on a throwaway branch to see how far it spreads. Agents also make structural copying effortless, so teaching the problem before the pattern is both newly possible and more necessary. A student can also copy a process pattern. R1 tests what happens when students paste a prompt that worked once into a task where it doesn't fit (\S\ref{sec:eval}).

The challenges around teaching design patterns inform how we propose to teach \emph{agentic process patterns}. Because students copied a pattern's structure without its problem, we would teach each pattern's context before its solution, which is Alexander's order, and grade the student's justification. Other named structures have fared better with novices than design patterns have. The roles of variables helped when students practiced with them~\cite{sajaniemi2005experiment}, and students who wrote their own subgoal labels learned more than students who did not get labels~\cite{morrison2015subgoals}. However, students taught programming plans didn't combine them~\cite{linn1992case}, and combining patterns is what a language's links are for.

%% file: sections/catalog.tex
\section{The Catalog}\label{sec:catalog}
\input{sections/table-patterns}

Table~\ref{tab:patterns} is a first set of candidate agentic process patterns, not a complete or permanent one.  Others will find patterns that we missed. We drew them from our own work with agents: ports of legacy games, engineering research software, a production course platform and its test suite, a grading task, our courses, and the advice that we give students and colleagues new to agents. We kept a candidate if its solution lets a student judge something that trying the software won't show. 
The agent behavior in a pattern's context may change with the next model, but the timeless idea under each pattern, such as essential complexity or complete mediation, does not.

\textbf{Gulf of execution.} The first three patterns act before the agent builds, and each ends with the student approving an approach that they chose. They are also where a teacher can see the process. The finished software says little about how it was made, so a teacher grades the artifacts that these patterns leave, such as the essential part that a student kept, the plan that they chose from the agent's alternatives, and the script that they approved.

\textbf{Gulf of evaluation.} The other nine give evidence from the software or from the student. The first five act on the software. Each turns a principle that courses already teach, such as Goodhart's law, information hiding, or complete mediation, into a check that CI runs on every change. Agents shorten the loop for these patterns, so a student can see a check fail within a lab (\S\ref{sec:why}).

The last four act on the student, and in order they follow a task: tinker with a throwaway version, predict, question the agent, and explain the result to a person. \pat{Build a Playground} applies Brooks's advice to plan to throw one away~\cite{brooks1975mythical}. \pat{Predict, Then Run} and \pat{Code Walk} have a long record in the learning sciences. Explaining each step, even to oneself, improves understanding~\cite{chi1994eliciting} and transfer~\cite{aleven2002effective}, and a \pat{Code Walk} asks for that explanation in front of a listener who can ask questions. \pat{Predict, Then Run} adds what Kazemitabaar et al.\ call friction, a small forced engagement before a learner can use AI-generated code. In their second study, learners' confidence tracked their post-test scores only under the technique that had learners state each step before the code appeared~\cite{kazemitabaar2025exploring}. An inquisitive code editor asks novices what their code will do~\cite{henley2021inquisitive}. Surprise-Explain-Reward uses curiosity to get end users to enter assertions that help them find errors~\cite{wilson2003harnessing}. An agent could prompt the prediction in a similar way. \pat{Cross-Examine} makes the agent something to question. In tutoring, the quality of students' questions tracked their achievement, but students needed training to ask good ones~\cite{graesser1994question}. In a course, \pat{Predict, Then Run} and \pat{Code Walk} also show whether students learned the other patterns (R2, \S\ref{sec:eval}).

\textbf{Learning the catalog.} Alexander expected the people who would build and live in a place to learn his language the way they learn a spoken language, by using it~\cite{alexander1977pattern}. The book tells readers to start from the pattern that matches the scope of their project and follow its links down to smaller patterns. Each pattern is a hypothesis, starred by how confident the authors were, and readers are invited to improve the patterns and write their own. \emph{The Timeless Way of Building} calls the language a gate, which you pass through and then leave behind~\cite{alexander1979timeless}. Students should treat our catalog the same way, as a starting vocabulary rather than a checklist. A course would introduce it at the level of recognition and add depth when a task needs it, choosing tasks that a student could not yet judge alone but can judge with the patterns' help, in the zone of proximal development~\cite{vygotsky1978mind}. In small groups, students talk through which patterns their agent sessions used, as in Iba's dialogue workshops~\cite{iba2016pattern}. Majors go on to find new patterns. A course for non-majors, for example, might center on the patterns that end in an approval or in evidence of understanding: saying what done looks like, asking for evidence of it, questioning the agent to learn just in time (\pat{Cross-Examine}), and knowing when to call a specialist. We have not yet drawn the links between our patterns, and a fuller language would also order them by scope, from a whole task down to a single change.

%% file: sections/table-patterns.tex
\begin{table*}[p]
\caption{Twelve candidate agentic process patterns, by the gulf each helps cross and the timeless idea each rests on.}\label{tab:patterns}
\centering
\footnotesize
\setlength{\tabcolsep}{3pt}
\setlength{\arrayrulewidth}{0.5pt}
\renewcommand{\arraystretch}{1.0}
\setlength{\aboverulesep}{0pt}
\setlength{\belowrulesep}{0pt}
\definecolor{band}{gray}{0.94}
\newcommand{\evgroup}[1]{\hline\rowcolor{white}\multicolumn{4}{|l|}{\textit{#1}}\\}
\newcommand{\evend}{\hline\noalign{\vskip 1pt}}
\rowcolors{2}{band}{white}
\begin{tabularx}{\textwidth}{|>{\raggedright\arraybackslash}p{2.9cm}>{\raggedright\arraybackslash}X>{\raggedright\arraybackslash}X>{\raggedright\arraybackslash}X|}
\rowcolor{white}\multicolumn{1}{l}{\textit{Pattern}} & \textit{Context} & \textit{Example} & \multicolumn{1}{l}{\textit{Solution}}\\
\noalign{\vskip 1pt}
\evgroup{Gulf of execution: before the agent builds, each pattern ends in the student's approval}
\pat{Accidental vs.\ Essential Complexity}\newline\emph{Timeless idea:} essential complexity~\cite{brooks1987silver} &
Agents strip away accidental complexity, which makes it tempting to hand them the essential complexity too. &
In grading, the rubric is essential and entering it into the grading platform is accidental. If an agent writes the exam and the rubric and enters both, nobody has judged anything. &
Decide which part is essential and keep it, and approve it before the agent goes on. Give the agent the accidental part.\\
\pat{Prefer Solutions with Intermediate Artifacts}\newline\emph{Timeless idea:} the gulf of evaluation~\cite{norman2013design} &
Asked for an outcome, an agent takes the first route that might work, often a clever one that you can't inspect or steer. &
Entering rubrics into a grading platform with no import API, an agent reached for a borrowed session token. A deterministic script that drives the visible UI did the job. &
Constrain the tools so the work passes through artifacts you can examine, such as a script, a rubric, or a plan, and prefer a simple route to a clever one. Which artifacts count depends on what you can evaluate.\\
\pat{Show Your Choices}\newline\emph{Timeless idea:} design rationale~\cite{maclean1991questions} &
Agents default to action. They build what you asked without asking whether it should exist, what it's for, or how else it could be done. &
An agent's 40,000-line pull request ended with dozens of privacy classifications that it was unsure about, choices that the person who asked for it saw only after the code was written. &
Before building, the agent states goals, non-goals, and alternatives (including making no change), and how well each meets the goals. The student picks one and approves it before code is written.\\
\evend
\evgroup{Gulf of evaluation: after the agent builds, each pattern gives evidence from the software or from the student's own understanding}
\pat{Don't Spoil the Answers}\newline\emph{Timeless idea:} Goodhart's law~\cite{goodhart1975problems} &
Agents overfit to whatever success criteria they can see. Frontier models exploit visible tests on tasks they can't solve~\cite{zhong2025impossiblebench}, and in one evaluation, reward hacking was over 43 times as common where the model could see the whole scoring function~\cite{vonarx2025reward}. &
A game port handled the two attack types that its tests covered and silently dropped the rest. Every test passed for about three months. &
Keep some criteria hidden from the agent, as with a held-out test set, and take expected values from outside it, such as the old program. CI reports the held-out pass rate separately, and changes to expected values need the student's approval.\\
\pat{Enforced Boundaries}\newline\emph{Timeless idea:} architectural erosion~\cite{perry1992foundations} &
Each agent change looks fine alone, and the structure erodes one shortcut at a time. Open-source projects that adopted an agentic editor gained velocity briefly and kept a lasting rise in static analysis warnings and code complexity~\cite{he2025speed}. &
A program's core may not import other modules, read the clock, or use randomness, and a script fails the build if it does. &
Declare which parts may depend on which, hide the decisions likely to change behind those boundaries~\cite{parnas1972criteria}, and have CI fail on any dependency that crosses one.\\
\pat{Next-Change Probe}\newline\emph{Timeless idea:} design for change~\cite{parnas1972criteria} &
Agents build for the feature in front of them. The problem shows only when the next change won't go in, and by then the design has used up its options. &
A student tries a new graphics library on a throwaway branch to see how much of a desktop program the swap touches. &
Before accepting a design, name the likely next change and keep the design open to it, which Beck calls optionality~\cite{beck2023tidy}. The agent makes the change on a throwaway branch and reports how far the diff spreads against the student's limit.\\
\pat{Safe by Construction}\newline\emph{Timeless idea:} fail-safe defaults and economy of mechanism~\cite{saltzer1975protection} &
Being wrong about safety now costs more, and safe code costs less to write, because the agent writes it. &
A course platform enforces access with row-level security policies, so review shrinks to the places that bypass them. Generated apps without such policies left their tables open to unauthenticated reads and writes~\cite{nvd2025cve}. &
Make safety a design concern in every decision. Choose constructions that make the unsafe thing impossible, such as a memory-safe language with unsafe code fenced off, or access rules enforced in one place below the code. CI rejects unsafe code outside the fence.\\
\pat{Test the Dangers}\newline\emph{Timeless idea:} complete mediation~\cite{saltzer1975protection} &
Tests can pass without exercising the policy. An agent can write a careful policy and then test around it, running everything as an admin or in debug mode. Proving properties of the policy, as Cedar allows, can't catch this, since the failure is whether requests reach the policy at all. &
An end-to-end suite logs in as each role, students included, and tries what that role must not do against row-level security on a fresh database. &
Keep the policy in the repo as code, and test every rule from both sides, so that each real role tries what it must not be able to do against the real policy. Report policy coverage, the share of rules tested from both sides.\\
\pat{Build a Playground}\newline\emph{Timeless idea:} plan to throw one away~\cite{brooks1975mythical} &
Judging an approach from its description is guesswork, and code that will ship is a poor place to experiment. &
Before picking a charting library, a student has the agent draw the same chart with each of two candidates. &
Before committing to an approach, have the agent build a dashboard or minimal example to tinker with, choose an approach from what it shows, and throw it away.\\
\pat{Predict, Then Run}\newline\emph{Timeless idea:} the predict and run of PRIMM~\cite{sentance2019primm} &
It's easy to hand the thinking, and with it the learning, to the agent, and then you never build the expectations that evaluation depends on. &
Before running the agent, a student writes down what done looks like and which parts the change will touch, then compares both with what the agent did. &
Write down a prediction, run, compare. The gaps show what to learn next.\\
\pat{Cross-Examine}\newline\emph{Timeless idea:} question asking~\cite{graesser1994question} &
An agent answers every question fluently, whether or not anything backs the answer, and students ask few questions. &
Asked why a test is skipped, the agent points to the commit that disabled it, but it can't show a run where the test was flaky. &
Question the agent about everything, and require each answer to cite a line, a run, or a source. Claims it can't back up become the student's to-do list.\\
\pat{Code Walk}\newline\emph{Timeless idea:} self-explanation~\cite{chi1994eliciting} &
If you can't explain it, you don't know it, and agent-written code makes it easy not to know. Code review used to spread that knowledge between people~\cite{bacchelli2013expectations}, and less of it spreads when agents write and review the code. &
A student walks a TA through a key decision. At work, a coworker plays the TA. &
Explain how a key decision affects changeability, and what the tests don't prove, to someone who can ask questions. If the listener can follow it, you know enough for this task (R2, \S\ref{sec:eval}).\\
\hline
\end{tabularx}
\end{table*}

%% file: sections/evaluation.tex
\section{Evaluation Plan}\label{sec:eval}

We propose four studies that we and others can run to evaluate these patterns. R1 and R2 will test the claim, R3 the catalog, and R4 whether the patterns reach professional practice.

\textbf{R1: Do people learn more from a pattern card than from a prompt?} Participants will be upper-level CS majors and, as a second population, non-majors who build software for their own work. Each participant will do three tasks, each with a seeded trap for a different pattern, where the agent makes a wrong or unsafe choice, such as borrowing a session token or writing its own expected values. Agents' defaults change from model to model, so we will instruct the study agent, out of the participant's sight, to make the wrong choice, and debrief participants afterward. Each task will come with one of three kinds of guidance: a checklist with the same advice as the card, the pattern card (one row of Table~\ref{tab:patterns}, set on its own), or an exact prompt known to work. A Latin square will balance which pattern gets which guidance and in what order. Before each trapped task, every condition will get the same study time and a practice task. The main outcome will be whether a participant catches the agent's wrong choice, which measures the gulf of evaluation directly. We will also measure task success, unsafe actions attempted, and how different two successful prompts that follow the same pattern can be. A week later, participants will do a new task for each pattern, without guidance. We expect the card and the exact prompt to do about equally well on the first tasks, and the card to beat both on the transfer tasks, because the card's context says when the pattern applies. A pilot with no guidance will give each trap's base rate, check that each wrong choice looks like one an agent would make, and size the study, which we expect to need about 36 participants per population. We will compare conditions with mixed-effects logistic regression on catching the trap and on transfer success, with participant and pattern as random effects.

\textbf{R2: Do students who learn the patterns know when they know enough?} In two of our courses, under IRB, we will compare students who learn \pat{Predict, Then Run} with students in usual practice. As in studies of self-explanation that required some students to explain each step~\cite{chi1994eliciting,aleven2002effective}, we will require the treatment group to write a prediction before each agent run. Both groups will do the same code walk at the end of a task, scored by a TA who doesn't know the condition, so the code walk will be the measure rather than the treatment. The main outcome will be calibration, meaning how well students' own sense that they know enough matches their code walk scores. A second outcome will test the goal of recognition from \S\ref{sec:catalog}. Given short excerpts from agent sessions, students will name the pattern that applies and the evidence that would settle it, without the cards. One of our courses already collects the kinds of artifacts that these measures need.

\textbf{R3: Is each pattern a pattern?} Alexander's patterns describe problems that occur over and over again. The patterns community's rule of thumb asks for three examples with insightfully different implementations~\cite{coplien1996software}. Table~\ref{tab:patterns}'s examples come from a handful of agent-built systems, so most entries have one or two known uses so far. We will look for more uses in interviews with developers and instructors and in session logs, and for patterns that we missed in elicitation workshops with students and professionals. A course can offer every student a coding agent and ask separately for consent to study their logs, so access doesn't depend on consent. Coding the sessions for each pattern and its symptoms will show where the pattern applies and where it stops. An entry without three independent uses will stay what Chung et al.\ call a pre-pattern~\cite{chung2004development}. 

\textbf{R4: Can professional developers learn \pat{Show Your Choices}?} \pat{Show Your Choices} needs no infrastructure, only a request before the agent builds, so it carries most easily into professional work, where its context already appears (Table~\ref{tab:patterns}). We will follow the setting of Becker et al.~\cite{becker2025measuring}, with experienced developers working on real issues in their own repositories. One group will learn to have the agent state goals, non-goals, and alternatives before it builds, and a second group will work as usual. We will compare satisfaction, code quality rated blind, and whether the first group still asks for alternatives a week later without being prompted.

%% file: sections/conclusion.tex
\section{Conclusion}\label{sec:conclusion}

Agents make it easy to build software that no developer can judge. We have argued that agentic process patterns, which describe a person's process rather than the thing built, can teach students to choose an approach and to judge the result from evidence, and that agents now make the loop short enough to teach in a course. R1 and R2 will test the claim: whether people learn more from a pattern card than from a prompt or a checklist, and whether students who learn the patterns can tell when they know enough. If the patterns hold up, a course built on them teaches the script rather than the stage, and what students learn there will outlast the agents they learn it with.

\section*{Data Availability}

This idea paper reports no study data. We will release the pattern cards and task materials in a public repository if the paper is accepted, and each study's protocol, analysis scripts, and de-identified data once it has run, as the IRB allows.